\documentclass[aps,prl,reprint,letterpaper,floatfix,raggedbottom,nobibnotes]{revtex4-2}
\usepackage{amsmath,amssymb,graphicx}
\usepackage{placeins}
\usepackage[colorlinks=true,linkcolor=blue,citecolor=blue,urlcolor=blue]{hyperref}
\newcommand{\lcdm}{\ensuremath{\Lambda\mathrm{CDM}}}
\newcommand{\software}[1]{\mbox{\textsc{#1}}}
\newcommand{\correspondingauthornote}{\thanks{\rightskip=0pt plus1fil\relax Corresponding authors: \href{mailto:hwyu@hunnu.edu.cn}{hwyu@hunnu.edu.cn}, \href{mailto:jjwei@pmo.ac.cn}{jjwei@pmo.ac.cn}, \href{mailto:xfwu@pmo.ac.cn}{xfwu@pmo.ac.cn}, \href{mailto:pxwu@hunnu.edu.cn}{pxwu@hunnu.edu.cn}.}}

\begin{document}

\title{Breaking Dark Energy Degeneracies with Fast Radio Bursts and Galaxy Clustering}

\author{Jincheng Wang$^1$}
\thanks{These authors contributed equally to this work.}
\author{Yang Liu$^2$}
\thanks{These authors contributed equally to this work.}
\author{Bao Wang$^{2,3}$}
\author{Hongwei Yu$^1$}
\correspondingauthornote
\author{Junjie Wei$^{2,3}$}
\correspondingauthornote
\author{Xuefeng Wu$^{2,3,4}$}
\correspondingauthornote
\author{Puxun Wu$^1$}
\correspondingauthornote

\affiliation{$^1$Department of Physics,  Key Laboratory of Low Dimensional Quantum Structures
		and Quantum Control of Ministry of Education, and Hunan Research Center of the Basic Discipline for Quantum Effects and Quantum Technologies, Hunan Normal University, Changsha, Hunan 410081, China}
		\affiliation{$^2$Purple Mountain Observatory, Chinese Academy of Sciences, No. 10 Yuanhua Road, Nanjing 210023, China}
\affiliation{$^3$School of Astronomy and Space Sciences, University of Science and Technology of China, Hefei 230026, China}
\affiliation{$^4$State Key Laboratory of Radio Astronomy and Technology, Purple Mountain Observatory, CAS}
 
\begin{abstract}

Recent measurements from the Dark Energy Spectroscopic Instrument (DESI),  combined with cosmic microwave background  and Type Ia  supernova observations, suggest dynamical dark energy, but  its physical origin remains uncertain.
The phenomenological $w_0w_a$CDM model with phantom-divide crossing and coupled quintessence (CQ), in which dark energy interacts with cold dark matter,
can exhibit nearly degenerate expansion histories despite their distinct effects on the growth of cosmic structure. 
We show that the complementary information on baryonic and total matter clustering encoded in fast radio burst (FRB) dispersion and galaxy number densities offers a means of distinguishing these scenarios. 
Galaxy clustering measurements from the DESI Legacy Imaging Surveys strengthen the Bayesian preference for CQ, while FRB measurements from CHIME/FRB Catalog~2 provide little additional support.  Future FRB surveys, however, could substantially enhance model discrimination. Assuming CQ as the fiducial cosmology,
we forecast that approximately 200,000 FRBs could yield strong Bayesian evidence for CQ over $\Lambda$CDM using multipoles up to $\ell=400$. The preference  for CQ over $w_0w_a$CDM approaches the strong-evidence threshold with two million FRBs at the same multipole cutoff and exceeds it with 200,000 FRBs if reliable modeling of nonlinear evolution and baryonic feedback enables the use of the FRB dispersion auto-power spectrum up to $\ell=1000$. The latter joint forecasts also reduce the posterior uncertainty in the matter clustering amplitude $S_8$ by $50$--$60\%$ within CQ. These results highlight the potential of FRB dispersion and galaxy clustering to break dark energy degeneracies and probe dark-sector interactions through their imprints on cosmic structure.

\end{abstract}
\maketitle
\raggedbottom
\clubpenalty=10000
\widowpenalty=10000

\section*{Introduction}

Recent baryon acoustic oscillation (BAO)  measurements from the Dark Energy Spectroscopic Instrument Data Release~2 (DESI DR2), in combination with cosmic microwave background (CMB) and Type Ia supernova (SNe Ia) observations, have provided indications of dynamical dark energy~\citep{DESI2025DR2,Lodha2025ExtendedDE,Wang2025CosmicAcceleration}. Within  the $w_0w_a$CDM framework, in which the dark energy equation of state is described  by the CPL parametrization~\citep{Chevallier2001,Linder2003}, $w(a)=w_0+w_a(1-a)$, with $w_0$ and $w_a$ being constant parameters and $a$ the scale factor, the combined data favor an evolving dark energy equation of state that may cross the phantom divide ($w=-1$). However, accommodating such a crossing within a theoretically consistent framework remains challenging.  A dark energy fluid with $w<-1$ and positive energy density violates the null energy condition (NEC), while a minimally coupled phantom scalar field with a negative kinetic term    suffers from ghost instabilities~\citep{Carroll2003PhantomStability,Vikman2005PhantomCrossing}. Nevertheless, an apparent crossing of the phantom divide does not necessarily imply the existence of a fundamental phantom degree of freedom.
  Coupled quintessence (CQ) offers an alternative explanation, in which a canonical scalar field exchanges energy with cold dark matter (CDM). Although the intrinsic equation of state of the quintessence field satisfies  $w_\phi\geq-1$, the effective dark energy equation of state inferred under the assumption of noninteracting dark sectors can exhibit phantom-divide crossing~\citep{Das2006SuperAcceleration,Wang2026CQEXP}.
 
Despite their distinct physical origins, the $w_0w_a$CDM and CQ models can exhibit nearly degenerate background expansion histories~\citep{Wang2026CQEXP}. Distinguishing these scenarios therefore requires information beyond the background evolution. Cosmological perturbations offer such a possibility because the interaction between dark energy and CDM modifies the growth of cosmic structure. 
In CQ with an exponential coupling, the linear evolution equations for CDM perturbations are given by 
(see Refs.~\citep{Amendola2000ScalarPerturbations,MaBertschinger1995Perturbations,Pettorino2008CoupledExtended,Chongchitnan2009Perturbations} or Appendix~\ref{app:models-kernels}):
\begin{equation}
 \begin{gathered}
  \delta_c'=-\theta_c-\frac{h'}{2}-\frac{\beta}{M_{\rm Pl}}\delta\phi',\\
  \theta_c'=-\mathcal H\theta_c+\frac{\beta}{M_{\rm Pl}}
   \left(\phi'\theta_c-k^2\delta\phi\right),
 \end{gathered}
 \label{eq:cq-perturbations}
\end{equation}
where $\delta_c$ and $\theta_c$ denote the CDM density contrast and velocity divergence, respectively,  $h$ is the trace of the spatial metric perturbation in synchronous gauge, $\phi$ and $\delta\phi$ are the background quintessence  field and its perturbation, respectively, $\mathcal H=a'/a$ is the conformal Hubble parameter, $k$ is the comoving wavenumber, $\beta$ is the dimensionless coupling parameter, and $M_{\rm Pl}$ is the reduced Planck mass. A prime denotes differentiation with respect to conformal time. Setting $\beta=0$ recovers the standard  uncoupled CDM evolution equations.

The dark-sector coupling modifies both the continuity and Euler equations for CDM, altering its density evolution and introducing a scalar-mediated force. Baryons, by contrast, remain directly uncoupled from dark energy and respond to the interaction only indirectly through the modified gravitational potentials. This asymmetric response can lead to different growth histories for baryonic and total matter perturbations, leaving characteristic imprints on their auto- and cross-power spectra. 

\begin{figure}[!tbp]
 \centering
 \includegraphics[width=0.98\columnwidth]{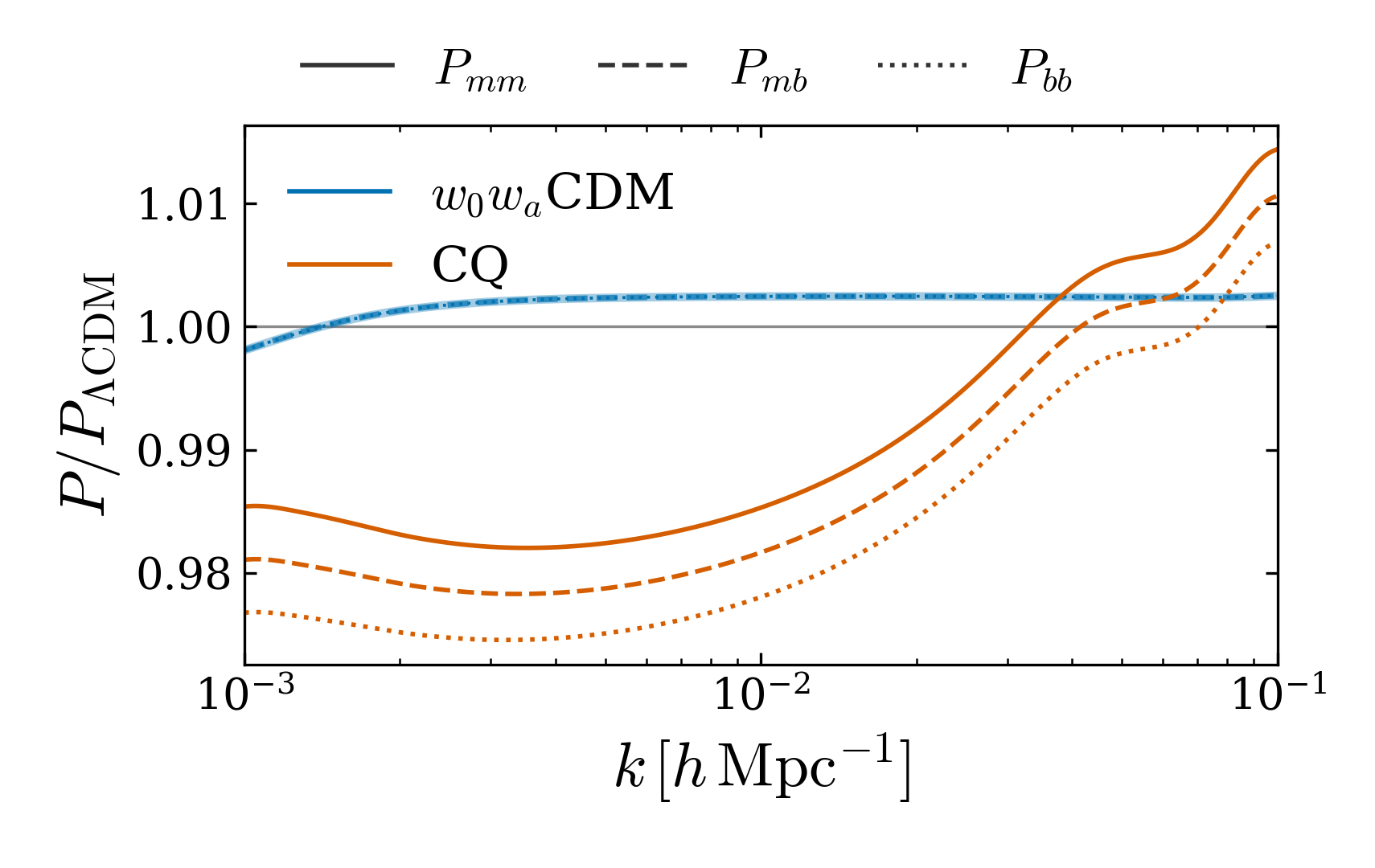}
 \caption{Present-day total matter and baryon auto-power spectra and their cross-power spectrum for $w_0w_a$CDM (blue) and CQ (orange), normalized to the corresponding $\Lambda$CDM spectra. For CQ, a coupling strength of $\beta=-0.05$ is adopted.
 }
 \label{fig1}
\end{figure}

Figure~\ref{fig1} illustrates these effects by comparing  the present-day power spectra predicted by  $w_0w_a$CDM and CQ with their $\Lambda$CDM counterparts,  where $P_{mm}$ and $P_{bb}$ denote the auto-power spectra of total matter and baryon density perturbations, respectively, and $P_{mb}$ denotes their cross-power spectrum.  While $w_0w_a$CDM produces small and nearly identical  fractional deviations in all three spectra, CQ exhibits more pronounced scale-dependent deviations and, importantly, a separation among the three power-spectrum ratios, reflecting the differential growth of baryonic and total matter perturbations.  Observables with complementary sensitivities to baryonic and total matter clustering may therefore help break the degeneracy between CQ and phenomenological dark energy models at the background level.

Fast radio bursts (FRBs) provide a promising probe of this differential growth. Their dispersion measures (DMs) encode the integrated distribution of free electrons along the line of sight and thus trace projected baryonic fluctuations~\citep{Macquart2020,Alonso2021DMAnisotropies}. On sufficiently large scales, the free-electron density contrast can be related to the baryon density contrast through $\delta_e=b_e\delta_b$, with $b_e\simeq1$. Galaxy number densities, in contrast, are commonly modeled as biased tracers of total matter fluctuations, $\delta_g=b_g\delta_m$, where $b_g$ is the galaxy bias. The cross-correlation between FRB DMs and galaxy number densities therefore provides complementary information on the relation between baryonic and total matter clustering~\citep{McCarty2026FRBGalaxyCross}. In this work, we jointly analyze the auto- and cross-power spectra of FRB DMs and galaxy number densities to investigate whether their complementary sensitivity to structure growth can distinguish dark energy models with nearly degenerate expansion histories and reveal signatures of dark-sector interactions.

 \section*{Observational data and Likelihood construction}
\label{sec:observations}

We construct the foreground galaxy sample from the North Galactic Cap region of the DESI Legacy Imaging Surveys DR8~\citep{Dey2019Legacy}, adopting selection cuts based on the Bright Galaxy Survey (BGS) criteria~\citep{RuizMacias2021BGS,Wang2025Catalog2}. These include an extinction-corrected $r$-band magnitude $m_r<20$, color and fiber-magnitude cuts, and photometric-quality requirements, together with masks excluding point sources and contaminated regions. We further restrict the sample to galaxies with photometric redshifts $0.1\leq z_{\rm ph}<0.5$ and uncertainties $\sigma_z<0.08$, obtaining a total of 5,524,729 galaxies. To characterize the survey footprint and angular selection function, we employ the official DR8 random catalogs~\citep{LegacyDR8Randoms}, with approximately 40 random points per galaxy. Details of the galaxy selection and random-catalog construction are given in Appendix~\ref{app:mock-covariance}.

For the FRB sample, we use the publicly available CHIME/FRB Catalog 2~\citep{CHIMEFRB2026Catalog2}. We select main-lobe detections with valid sky positions and dispersion measures (DMs) obtained using \software{fitburst}~\citep{Fonseca2024Fitburst} and exclude sources with Galactic disk contributions exceeding $100\ \mathrm{pc\,cm^{-3}}$, as estimated using the NE2001 model~\citep{Cordes2002,Wang2025Catalog2}. To avoid multiple counting, we retain only the first sub-burst of each event and the earliest detected event from each repeating source. These selection criteria yield 2,866 distinct FRB sources.  After subtracting the Galactic disk contribution predicted by NE2001,
we construct the DM fluctuation field by subtracting the sample mean, $\langle\mathrm{DM}\rangle=623.64\ \mathrm{pc\,cm^{-3}}$.

We jointly analyze the galaxy ($gg$) and FRB dispersion measure ($DD$) auto-power spectra, together with their cross-power spectrum ($gD$), using the catalog-based pseudo-$C_\ell$ estimator implemented in \software{NaMaster}~\citep{Hivon2002MASTER,Alonso2019,Wolz2025}. After subtracting the shot-noise contributions from the auto-spectra, we restrict our analysis to  the multipole range $80\leq\ell\leq400$. The lower cutoff reduces the impact of  large-scale measurement uncertainties and inaccuracies associated with the Limber approximation, while the upper cutoff is chosen to mitigate uncertainties arising from nonlinear galaxy bias and baryonic feedback~\citep{Desjacques2018GalaxyBias,vanDaalen2011Feedback}.

We split the observed galaxy sample into four equal-width photometric-redshift bins spanning   $0.1\leq z_{\rm ph}<0.5$.   For each bin, we measure ten logarithmically spaced bandpowers for both the $gg$ and $gD$ spectra. Together with the ten $DD$ bandpowers measured from the full FRB sample, these form a 90-component data vector,
\begin{equation}
 \boldsymbol d=(\boldsymbol d_{gg},\boldsymbol d_{gD},\boldsymbol d_{DD}).
 \label{eq:data-vector}
\end{equation}
We estimate  the full covariance matrix $\widehat{\boldsymbol C}_{\rm JK}$  using a common set of spatial jackknife regions \citep{Norberg2009Covariance,Friedrich2016InternalCovariance}, retaining all cross-covariance blocks  between the different spectra and redshift bins.  To approximately account for finite-sample bias in the inverse covariance, we adopt a Hartlap-type rescaling~\citep{Hartlap2007},
\begin{equation}
 \widehat{\boldsymbol\Psi}=
 \frac{N_{\rm JK}-N_d-2}{N_{\rm JK}-1}
 \widehat{\boldsymbol C}_{\rm JK}^{-1},
 \label{eq:precision}
\end{equation}
where $N_{\rm JK}=1000$ is the number of jackknife regions and $N_d=90$ is the dimension of the joint data vector.

We consider three cosmological models:  $\Lambda$CDM, $w_0w_a$CDM, and CQ, adopting an exponential scalar-field potential $V(\phi)\propto e^{-\lambda\phi/M_{\rm Pl}}$ for CQ. We choose $\lambda>0$ as a sign convention and focus on the $\beta<0$ branch, which admits a reversal of the scalar-field motion and effective phantom-divide crossing~\citep{Wang2026CQEXP,Baldi2012BouncingCQ,VanDeBruck2017CQBackground}. We compute the  background evolution  and linear cosmological perturbations using a modified version of \software{camb} \citep{Lewis2000}. Nonlinear corrections and the effects of baryonic feedback  are modeled using  \software{hmcode} \citep{Mead2015HaloModel,Mead2016ExtendedHaloModel,Mead2021}, adopting a fixed active galactic nucleus (AGN) feedback parameter $\log_{10}(T_{\rm AGN}/{\rm K})=7.8$.   The theoretical angular power spectra are obtained  by projecting the three-dimensional baryon and total matter power spectra according to Eq.~\eqref{eq:angular-power-definition} in Appendix~\ref{app:projection-kernels}.

We incorporate the redshift distributions of the galaxy and FRB samples  and convolve the theoretical angular power spectra with the corresponding measurement bandpower windows. Each galaxy redshift bin $i$ is assigned a scale-independent galaxy bias $b_{g,i}$, jointly fitted with the cosmological parameters and consistently applied to both the $gg$  and  $gD$  spectra. The resulting bandpowers form the theoretical data vector
\begin{equation}
 \boldsymbol t=(\boldsymbol t_{gg},\boldsymbol t_{gD},\boldsymbol t_{DD}),
 \label{eq:theory-vector}
\end{equation}
where $\boldsymbol t_{gg}$, $\boldsymbol t_{gD}$, and $\boldsymbol t_{DD}$ denote the predicted bandpower vectors for the corresponding angular power spectra. Then, we can construct a joint  likelihood for the three spectra, \begin{equation}
 -2\ln\mathcal L_{gg+gD+DD}=
 [\boldsymbol d-\boldsymbol t]^{\mathsf T}
 \widehat{\boldsymbol\Psi}
 [\boldsymbol d-\boldsymbol t]+{\rm const}.
 \label{eq:gggddd-likelihood}
\end{equation}

\section*{Constraints from current observations}
\label{sec:observed-results}

We combine the galaxy--FRB likelihood with Planck PR4 CMB temperature, polarization, and lensing data~\citep{Planck2020Likelihoods,Rosenberg2022CamSpec,Carron2022PR4Lensing}, DESI DR2 BAO measurements~\citep{DESI2025DR2}, and DES-Dovekie Type Ia supernova (SNe Ia) data \citep{Popovic2026}. We define  the CMB+BAO+SNe Ia combination as  the baseline dataset (Base) and assess the additional constraining power of galaxy clustering and FRB dispersion by comparing the results from Base alone, Base+$gg$, and Base+$gg$+$gD$+$DD$.

We quantify the relative Bayesian support for a model $M$ over $\Lambda$CDM using the log Bayes factor, $\Delta\ln Z_M=\ln Z_M-\ln Z_{\lcdm}$, where $Z_M$ denotes the Bayesian evidence for model $M$ and $\Delta\ln Z_M>0$ indicates a  preference for  $M$ over \lcdm{}~\citep{KassRaftery1995BayesFactors}. Following the interpretation of the Jeffreys scale adopted in Ref.~\citep{Trotta2008Bayes},  we regard $|\Delta\ln Z|<1$ as inconclusive, with thresholds of 1, 2.5, and 5 corresponding to  weak, moderate, and strong evidence, respectively. 

The results are summarized in Table~\ref{tab1}. The Base dataset moderately favors CQ over $\Lambda$CDM ($\Delta\ln Z_{\rm CQ}=2.72$), while the evidence for $w_0w_a$CDM remains inconclusive ($\Delta\ln Z_{w_0w_a{\rm CDM}}=-0.13$). Adding the galaxy auto-spectrum $gg$ increases the corresponding values to $3.92$ and $0.45$, raising the log Bayes factor in favor of CQ over $w_0w_a$CDM from $2.85$ to $3.47$. This enhanced discrimination is consistent with the distinct effects of dark-sector coupling on structure growth [Eq.~\eqref{eq:cq-perturbations}]. Including $gD$ and $DD$ yields only a marginal increase in the log Bayes factor to 3.57, indicating that the galaxy auto-power spectrum accounts for most of the additional discriminatory power with the current FRB sample. Nevertheless, these results illustrate the potential of structure-growth observables to distinguish CQ from phenomenological dark energy models, motivating further investigations with larger FRB samples. Further details of the parameter constraints are presented in Appendix~\ref{app:priors-posteriors}.

\begin{table}[htb]
 \centering
 \caption{
Log Bayes factors for $w_0w_a$CDM and CQ relative to \lcdm{} for the current observational datasets and mock FRB forecasts. All three angular power spectra are restricted to $80\leq\ell\leq400$. The mock FRB catalogs are generated assuming CQ as the fiducial cosmology.
}
 \label{tab1}
 \begin{tabular*}{0.85\columnwidth}{@{\extracolsep{\fill}}lcc@{}}
 \hline\hline
 Data & $w_0w_a$CDM & CQ \\
 \hline
 Base & $-0.13$ & 2.72 \\
 Base+$gg$ & 0.45 & 3.92 \\
 Base+$gg$+$gD$+$DD$ & 0.43 & 4.00 \\
  \hline
 \begin{tabular}[t]{@{}l@{}}Base+$gg$+mock $gD$+mock $DD$ \\ ($2\times10^5$ FRBs)\end{tabular} & 1.84 & 6.20 \\
 \begin{tabular}[t]{@{}l@{}}Base+$gg$+mock $gD$+mock $DD$ \\ ($2\times10^6$ FRBs)\end{tabular} & 2.43 & 7.23 \\
 \hline\hline
 \end{tabular*}
\end{table}

\section*{Forecasts for future FRB surveys}
\label{sec:mock-design}

The ability of  current galaxy--FRB measurements  to distinguish CQ from $w_0w_a$CDM remains limited by degeneracies with galaxy bias and the small number of observed FRBs.  The freedom in galaxy bias  can partially absorb cosmology-dependent differences in the amplitudes of  the $gg$ and $gD$ spectra~\citep{ZhengWeinberg2007Bias,WechslerTinker2018GalaxyHalo}, while the limited FRB sample size leads to substantial statistical uncertainties in the $DD$ and $gD$  spectra. Future FRB surveys offer a promising opportunity for overcoming these limitations. In particular, the $DD$ spectrum  is independent of galaxy bias, while the $gD$ spectrum provides complementary information on the correlation between baryonic and total matter fluctuations~\citep{Sharma2026FRBGalaxyJoint}. We therefore use mock FRB catalogs to investigate how improved measurements of these spectra can distinguish CQ from phenomenological dark energy models with nearly degenerate background expansion histories.

Motivated by the Bayesian preference for CQ in  current observations, we adopt its best-fit parameters as our fiducial cosmology. We consider mock FRB catalogs containing $2\times10^5$ and $2\times10^6$ sources, which are comparable in size to the catalogs that  proposed future facilities  such as DSA/Chronoscope~\citep{Connor2026Chronoscope} and an expanded SKA~\citep{Xiao2022FRBCosmicStrings} may eventually deliver. Under the assumption that CQ describes the underlying cosmology,  we  assess how increasing the FRB sample size improves cosmological parameter constraints and the ability to discriminate between dark energy models.

We generate mock FRB catalogs within the overlapping galaxy--FRB survey footprint, drawing the DM fluctuation field conditional on the observed galaxy density field to reproduce the fiducial galaxy--DM correlations. At each mock FRB position, we add independent stochastic DM scatter with an assumed observer-frame rms of $100\ \mathrm{pc\,cm^{-3}}$. The resulting $gD$ and $DD$ spectra are estimated using the same catalog-based estimator as for the observed data, with the joint covariance matrices  obtained from spatial jackknife resampling. The fiducial cosmological parameters and details of the mock construction are provided  in Appendix~\ref{app:mock-frb}. Complementary mock-based studies have explored the sensitivity of FRB DM auto-correlations to host-galaxy and Galactic foreground uncertainties~\citep{Wang2026DMAutoPower}.

As shown in Table~\ref{tab1},
replacing the current FRB-related measurements with those obtained from the mock catalogs strengthens the Bayesian support for both $w_0w_a$CDM and CQ relative to $\Lambda$CDM, with a more pronounced improvement for CQ.  For mock samples containing $2\times10^5$ and $2\times10^6$ FRBs,  $\Delta\ln Z_{\rm CQ}$ increases from the current value 4.00 to 6.20 and 7.23, respectively, while $\Delta\ln Z_{w_0w_a{\rm CDM}}$ increases from 0.43 to 1.84 and 2.43.   The corresponding log Bayes factors in favor of CQ over $w_0w_a$CDM are 4.36 and 4.80, respectively,  compared with 3.47 for Base+$gg$. This improvement illustrates the additional discriminatory power of future FRB observations, which complement galaxy clustering by providing sensitivity to the baryon--matter cross-power spectrum $P_{mb}$ through $gD$ and to the baryon auto-power spectrum $P_{bb}$ through $DD$, as well as by probing structure growth independently of galaxy bias through $DD$.

Assuming CQ as the fiducial cosmology, our forecasts suggest that a sample of $2\times10^5$ FRBs could provide strong Bayesian evidence for CQ over $\Lambda$CDM. Distinguishing CQ from $w_0w_a$CDM is more challenging, with a sample of $2\times10^6$ FRBs bringing the preference close to the same evidence threshold.

\section*{Discriminatory power of small-scale DM fluctuations}

\begin{figure}[!tbp]
 \centering
 \includegraphics[width=\columnwidth]{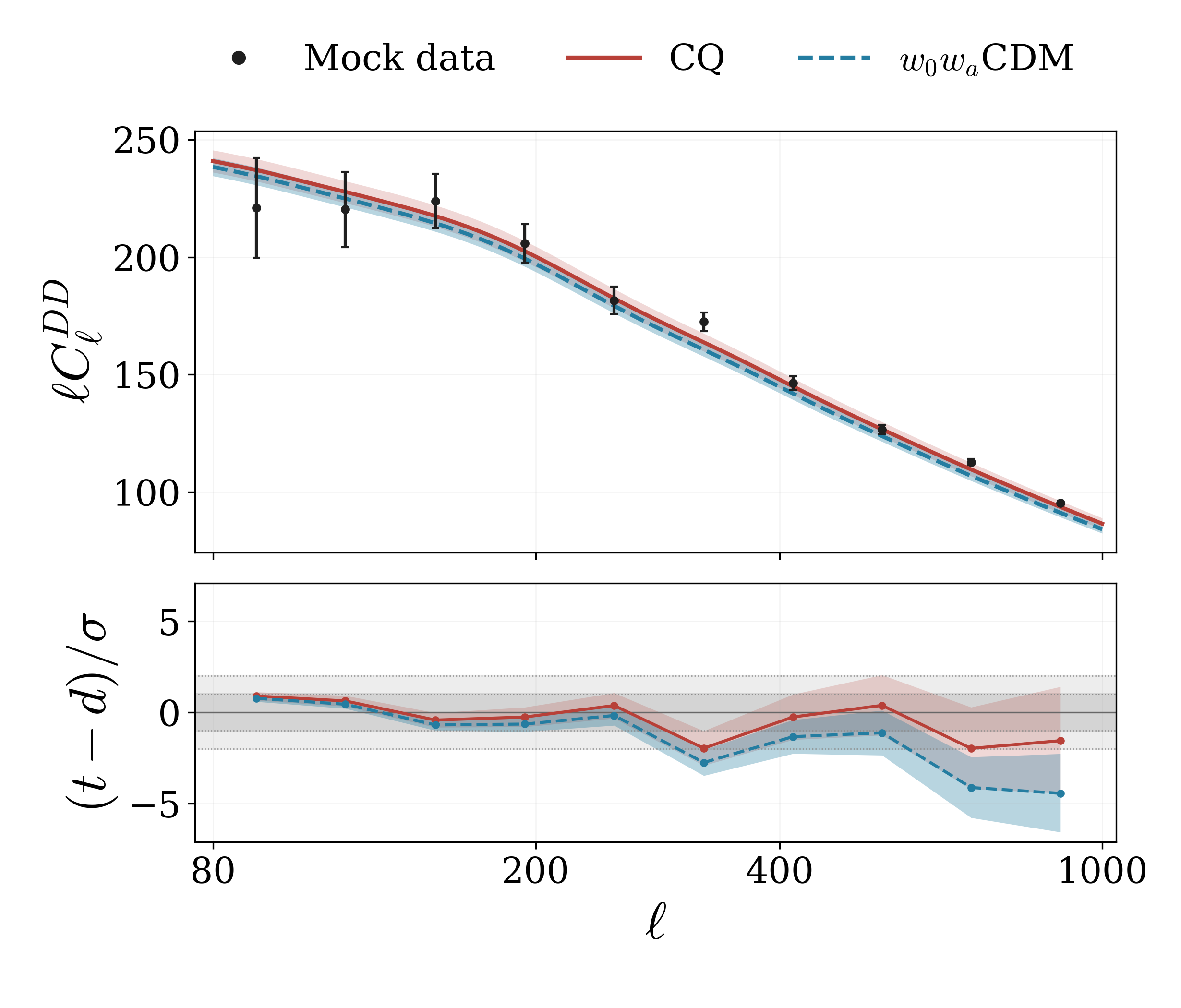}
 \caption{
 Mock FRB DM auto-power spectrum for a sample of $2\times10^6$ FRBs, with uncertainties estimated from spatial jackknife resampling. The curves and shaded regions show the median posterior predictions and their 68\% credible intervals for CQ and $w_0w_a$CDM, obtained from the joint analysis of Base+$gg$+$gD$+$DD$. The lower panel shows residuals.}
 \label{fig2}
\end{figure}

\begin{figure*}[!tp]
 \centering
 \includegraphics[width=\textwidth]{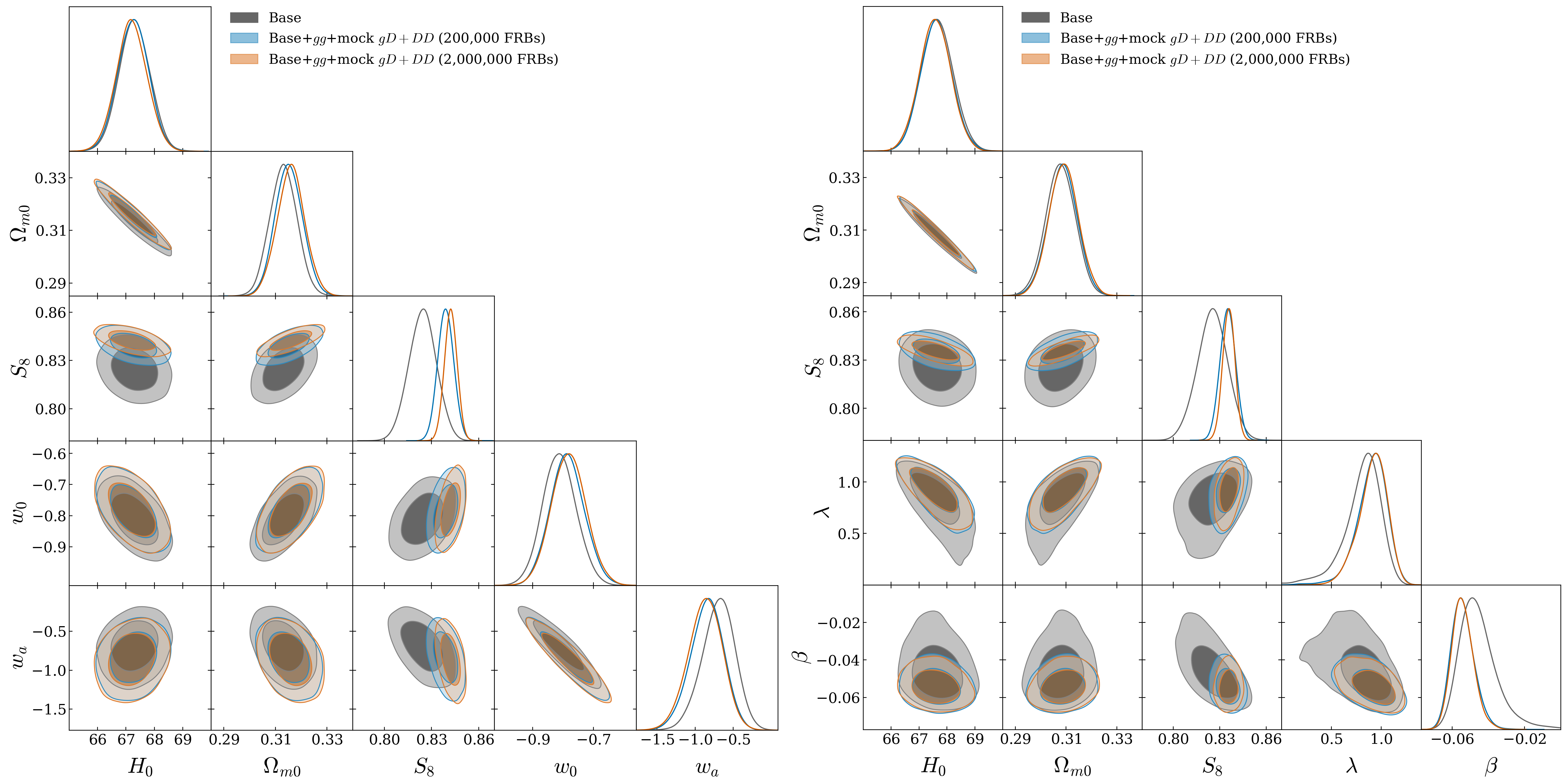}
 \caption{Marginalized posteriors for $w_0w_a$CDM (left) and CQ (right), comparing Base alone (gray) with Base+$gg$+mock $gD$+mock $DD$ for samples of $2\times10^5$ (blue) and $2\times10^6$  (orange) FRBs. The mock DM auto-power spectrum spans $80\leq\ell\leq1000$, while the $gg$ and $gD$ spectra are restricted to $80\leq\ell\leq400$. Here, $\Omega_{m0}$ denotes the present-day matter density parameter, and $H_0$ is given in units of $\mathrm{km\,s^{-1}\,Mpc^{-1}}$.}
 \label{fig3}
\end{figure*}

Progress in modeling nonlinear structure formation  and baryonic feedback~\citep{Medlock2025FRBFeedback,Reischke2026FRBLensing,Leung2025BaryonNulling,Zhou2026DMOCounterpart,ReischkeHagstotz2026FRBFeedback,EbinaWhite2026FRBGalaxyFeedback} may enable reliable extraction of cosmological information from the FRB DM auto-power spectrum at higher multipoles.  To assess the potential gain from such information, we extend the mock $DD$ analysis to $\ell_{\max}=1000$ using the same FRB catalogs,
while retaining the multipole range $80\leq\ell\leq400$ for the $gg$ and $gD$ spectra, since our galaxy-clustering model does not adequately reproduce the observed spectra at higher multipoles.

Figure~\ref{fig2} compares the mock $DD$ power spectrum for $2\times10^6$ FRBs with the posterior predictions  of CQ and $w_0w_a$CDM obtained from the joint analysis of Base+$gg$+$gD$+$DD$. 
At higher multipoles, the separation between the predictions of the two models becomes more pronounced relative to the forecast uncertainties, suggesting that small-scale FRB DM fluctuations may provide additional discriminatory power beyond that available from larger-scale measurements.

Extending the $DD$ spectrum to $\ell_{\max}=1000$ strengthens the Bayesian preference for CQ over both $\Lambda$CDM and $w_0w_a$CDM, as shown in Table~\ref{tab2}. Notably, under the CQ fiducial cosmology, a sample of $2\times10^5$ FRBs  yields  a log Bayes factor of 5.14 in favor of CQ over $w_0w_a$CDM, slightly exceeding the adopted strong-evidence threshold and surpassing the value obtained with a tenfold larger FRB sample restricted to $\ell_{\max}=400$. 
These forecasts illustrate the potential importance of small-scale DM information for distinguishing interacting dark energy from phenomenological dynamical dark energy, provided that nonlinear evolution and the effects of baryonic feedback on the free-electron distribution can be reliably modeled.

\begin{table}[!tbp]
 \centering
 \caption{
 Log Bayes factors relative to  \lcdm{} for the mock FRB forecasts, extending the DM auto-power spectrum to $80\leq\ell\leq1000$ while retaining the multipole range $80\leq\ell\leq400$ for the galaxy auto-power and galaxy--DM cross-power spectra.}
 \label{tab2}
 \setlength{\tabcolsep}{2pt}
 \begin{tabular*}{0.7\columnwidth}{@{\extracolsep{\fill}}lcc@{}}
 \hline\hline
 Data & $w_0w_a$CDM & CQ \\
 \hline
 \begin{tabular}[t]{@{}l@{}}Base+$gg$+mock $gD{+}DD$ \\ ($2\times10^5$ FRBs)\end{tabular} & 2.50 & 7.64 \\
 \begin{tabular}[t]{@{}l@{}}Base+$gg$+mock $gD{+}DD$ \\ ($2\times10^6$  FRBs)\end{tabular} & 2.99 & 8.44 \\
 \hline\hline
 \end{tabular*}
\end{table}

As shown in Fig.~\ref{fig3}, adding mock galaxy--FRB measurements leaves the constraints on background parameters
nearly unchanged but substantially improves those on structure growth. In CQ, the posterior uncertainty in  the matter clustering amplitude $S_8=\sigma_8\sqrt{\Omega_{m0}/0.3}$ decreases from 0.010 for Base alone to 0.005 and 0.004 for samples containing $2\times10^5$ and $2\times10^6$ FRBs, respectively. Here, $\Omega_{m0}$ is the present-day  matter density parameter, and $\sigma_8$ is the present-day rms amplitude of linear matter density fluctuations smoothed over spheres of radius $8h^{-1}\,\mathrm{Mpc}$, where $h\equiv H_0/(100\ \mathrm{km\,s^{-1}\,Mpc^{-1}})$.
Meanwhile, the posterior uncertainty in the dark-sector  coupling parameter $\beta$ decreases from 0.010 to 0.0065 and 0.0060, respectively. These improvements highlight the potential of FRB dispersion and galaxy clustering to probe dark-sector interactions through their effects on structure growth and, more broadly, to investigate other physics affecting matter clustering, such as nonstandard dark matter scenarios and massive neutrinos.

\section*{Conclusions and discussions}
\label{sec:implications}

Recent DESI BAO measurements, combined with CMB and SNe Ia observations, have provided intriguing indications of dynamical dark energy, but its physical origin remains uncertain. In particular,  phenomenological dark energy models exhibiting phantom-divide crossing and coupled quintessence can reproduce nearly degenerate background expansion histories despite their distinct underlying dynamics. In this work, we have shown that the complementary sensitivity of galaxy clustering and FRB dispersion to total matter and baryonic fluctuations offers a means of distinguishing these scenarios through their effects on the growth of cosmic structure.
Current galaxy--FRB observations strengthen the Bayesian preference for CQ, with the galaxy auto-power spectrum accounting for most of the gain. Our forecasts, however, indicate that future FRB surveys could substantially enhance the ability to discriminate between CQ and $w_0w_a$CDM.

Assuming CQ as the fiducial cosmology, we find  that a sample of approximately $2\times10^5$ FRBs can provide  strong Bayesian evidence for CQ over $\Lambda$CDM using multipoles up to $\ell\leq400$. However, distinguishing CQ from $w_0w_a$CDM is more challenging, with even a sample of $\sim2\times10^6$ FRBs falling slightly short of the same evidence threshold. Extending the FRB DM auto-power spectrum to $\ell_{\max}=1000$ substantially improves the discriminatory power: a sample of $\sim2\times10^5$ FRBs yields a log Bayes factor of 5.14 in favor of CQ over $w_0w_a$CDM, surpassing that obtained with a tenfold larger FRB sample restricted to $\ell_{\max}=400$. This result illustrates the  importance of small-scale DM fluctuations, provided that nonlinear evolution and baryonic feedback can be reliably modeled.

The joint analysis of galaxy and FRB angular power spectra also substantially tightens constraints on structure growth and dark-sector coupling, reducing the forecast uncertainties in $S_8$ and $\beta$ by up to 60\% and 40\%, respectively. Although the quantitative discriminatory power depends on the assumed FRB population, the accuracy of nonlinear modeling, and the fiducial cosmology, our results demonstrate the potential of FRB dispersion and galaxy clustering as complementary probes of dark energy dynamics beyond the background expansion. Their ability to probe the relation between baryonic and total matter clustering opens a promising avenue for testing dark-sector interactions and, more broadly, investigating new physics affecting the growth of cosmic structure.

\begin{acknowledgments}
This work was supported in part by the NSFC under Grant Nos.~12275080, 12635002 and 12603008, the Innovative Research Group of Hunan Province under Grant No.~2024JJ1006, the China Postdoctoral Science Foundation under Grant No.~2025M783235, and the Postdoctoral Fellowship Program of CPSF under Grant No.~GZC20261721.
\end{acknowledgments}

\bibliographystyle{apsrev4-2}
\bibliography{gggddd}

\appendix
\setcounter{secnumdepth}{1}

\section{Coupled quintessence }
\label{app:models-kernels}

We consider a canonical quintessence scalar field $\phi$ conformally coupled to CDM through an exponential coupling function. The dark-sector action is given by~\citep{Damour1990DarkDilaton,Amendola2000,Pettorino2008CoupledExtended,Wang2026CQEXP}
\begin{equation}
 \begin{gathered}
  S_{\rm dark}=\int d^4x\sqrt{-g}\left[
   -\frac12 g^{\mu\nu}\partial_\mu\phi\partial_\nu\phi-V(\phi)\right]\\
  {}+S_c[A^2(\phi)g_{\mu\nu},\psi_c],\qquad
  A(\phi) \equiv e^{-\beta\phi/M_{\rm Pl}},
 \end{gathered}
 \label{eq:cq-action-appendix}
\end{equation}
where $g$ is the determinant of the metric $g_{\mu\nu}$, $\psi_c$  collectively represents the CDM degrees of freedom, $V$ is the quintessence potential, $\beta$ characterizes  the coupling strength,  and $M_{\rm Pl}=(8\pi G)^{-1/2}$ is the reduced Planck mass. Baryons and radiation remain minimally coupled to the metric $g_{\mu\nu}$. The  energy density and pressure  of the quintessence field are given by
\begin{equation}
 \rho_\phi=\frac{\phi'^2}{2a^2}+V,\qquad
 p_\phi=\frac{\phi'^2}{2a^2}-V.
 \label{eq:cq-density-pressure}
\end{equation}
Here, $a$ is the scale factor, and primes denote derivatives with respect to conformal time $\eta$.  For $\rho_\phi>0$, the intrinsic equation of state satisfies $w_\phi \equiv p_\phi/\rho_\phi\geq-1$. Varying the action with respect to $\phi$ gives the modified Klein--Gordon equation,
\begin{equation}
 \phi''+2\mathcal H\phi'+a^2V_{,\phi}
  =a^2\frac{\beta}{M_{\rm Pl}}\rho_c,
 \label{eq:cq-background-field}
\end{equation}
which, upon multiplication by $\phi'/a^2$, yields the scalar-field continuity equation, 
\begin{equation}
\rho_\phi'+3\mathcal H(\rho_\phi+p_\phi)=Q,
\qquad Q\equiv \frac{\beta}{M_{\rm Pl}}\rho_c\phi'.
\end{equation}
Here, $\mathcal H=a'/a$ is the conformal Hubble rate.
 
The coupling induces a field-dependent CDM particle mass, $m_c\propto A(\phi)$, while preserving the comoving particle number, $(a^3n_c)'=0$, where $n_c$ is the physical CDM number density.  Using $\rho_c=m_cn_c$, we obtain the CDM continuity equation:
\begin{equation}
 \rho_c'+3\mathcal H\rho_c
  =-Q.
 \label{eq:cq-cdm-background-derivation}
\end{equation}
Thus, CDM and quintessence exchange energy while the total dark-sector energy--momentum tensor remains conserved. With our sign convention, $Q>0$ corresponds to energy transfer from CDM to quintessence,  whereas $Q<0$ corresponds to energy transfer in the opposite direction.

To describe the background evolution in terms of an effective dark energy component that is separately conserved, we subtract a reference noninteracting CDM density $\rho_{c0}a^{-3}$ from the total dark-sector density, where $\rho_{c0}$ is the present-day CDM density and $a_0=1$~\citep{Das2006SuperAcceleration}:
\begin{equation}
\Delta\rho_c\equiv\rho_c-\rho_{c0}a^{-3},\qquad
\rho_{\rm DE,eff}\equiv\rho_\phi+\Delta\rho_c.
\label{eq:cq-effective-density}
\end{equation}
Total dark-sector conservation then gives
\begin{equation}
\rho_{\rm DE,eff}'+3\mathcal H
(\rho_{\rm DE,eff}+p_\phi)=0,
\label{eq:cq-effective-continuity}
\end{equation}
implying $p_{\rm DE,eff}=p_\phi$ and $w_{\rm DE,eff}=p_\phi/(\rho_\phi+\Delta\rho_c)$.  It follows that
\begin{equation}
 1+w_{\rm DE,eff}=
 \frac{\phi'^2/a^2+\Delta\rho_c}
 {\rho_\phi+\Delta\rho_c}.
\end{equation}
Provided that $\rho_{\rm DE,eff}>0$, the effective equation of state  falls below $-1$ when $\Delta\rho_c<-\phi'^2/a^2$. Thus, the interaction-induced modification of the CDM density evolution can give rise to effective  phantom behavior and phantom-divide crossing without requiring a fundamental phantom degree of freedom.

Although the background expansion of CQ can closely resemble that of phenomenological dynamical dark energy models, the dark-sector coupling introduces additional terms into the evolution equations for cosmological perturbations. These modifications provide a physical basis for distinguishing the models through observations of structure growth. To illustrate this, we work in synchronous gauge, with the perturbed metric  $ds^2=a^2[-d\eta^2+(\delta_{ij}+h_{ij})dx^i dx^j]$. In Fourier space, we define the CDM density contrast  as $\delta_c=\delta\rho_c/\rho_c$ and velocity divergence as $\theta_c=i\boldsymbol k\cdot\boldsymbol v_c$, where $\boldsymbol v_c$ is the CDM peculiar velocity~\citep{MaBertschinger1995Perturbations}.

The conformal coupling leads to a modified CDM energy--momentum conservation equation, $\nabla_\mu T_c^{\mu\nu}=(\beta/M_{\rm Pl})\rho_c\nabla^\nu\phi$. At linear order, its temporal component gives~\citep{Pettorino2008CoupledExtended,Kase2020CoupledPerturbations}\begin{equation}
 \begin{gathered}
  \delta\rho_c'+3\mathcal H\delta\rho_c
   +\rho_c\left(\theta_c+\frac{h'}2\right)\\
  =-\frac{\beta}{M_{\rm Pl}}
   \left(\phi'\delta\rho_c+\rho_c\delta\phi'\right),
 \end{gathered}
 \label{eq:cq-perturbed-energy}
\end{equation}
where $h=\delta^{ij}h_{ij}$ denotes the trace of the spatial metric perturbation and $\delta\phi$ is the scalar-field perturbation. 
Using $\delta\rho_c=\rho_c\delta_c$ and the background continuity equation, the coupling terms proportional to $\phi'\delta_c$ cancel, yielding
\begin{equation}
 \delta_c'=-\theta_c-\frac{h'}2
  -\frac{\beta}{M_{\rm Pl}}\delta\phi'.
 \label{eq:cq-density-derivation}
\end{equation}

Taking the divergence of the spatial components of the modified conservation equation gives
\begin{equation}
 (\rho_c\theta_c)'+4\mathcal H\rho_c\theta_c
  =-\frac{\beta}{M_{\rm Pl}}\rho_c k^2\delta\phi.
 \label{eq:cq-perturbed-momentum}
\end{equation}
Using the background CDM continuity equation, this reduces to
\begin{equation}
 \theta_c'+\left(\mathcal H-\frac{\beta\phi'}{M_{\rm Pl}}\right)\theta_c
  =-\frac{\beta}{M_{\rm Pl}}k^2\delta\phi. 
 \label{eq:cq-euler-derivation}
\end{equation}
The dark-sector coupling therefore modifies the effective Hubble drag and introduces a scalar-mediated force in the CDM Euler equation. Since the corresponding baryon evolution equations contain no direct coupling to the quintessence field, baryonic and CDM perturbations generally respond differently to the dark-sector interaction. This asymmetric response can induce differential growth between baryonic and total matter perturbations, as illustrated in Fig.~\ref{fig1}, providing information on the dark-sector coupling beyond that encoded in the background expansion history.

\section{Galaxy sample and random catalog}
\label{app:mock-covariance}

We construct the North-field BGS sample from primary sources in DR8 using photometric selection criteria and excluding point sources~\citep{Wang2025Catalog2}. Specifically, we require the Galactic-extinction-corrected magnitudes to satisfy $m_r<20$, $-1<m_g-m_r<4$, and $-1<m_r-m_z<4$. The $r$-band fiber-aperture magnitude is required to satisfy $m_{r,{\rm fib}}<22.9+(m_r-17.8)$ for $m_r<17.8$ and $m_{r,{\rm fib}}<22.9$ for $17.8\leq m_r<20$~\citep{RuizMacias2021BGS}. To ensure imaging quality, we require, in each of the $g$, $r$, and $z$ bands, at least two observations~\citep{Wang2025Catalog2}, a masked-pixel fraction below 0.4, a fraction of model flux within the fitted image greater than 0.3, and a ratio of contaminating flux from neighboring sources to the source flux below 5~\citep{RuizMacias2021BGS}. We further exclude sources with any of the imaging mask bits 1, 5, 6, 7, 8, 9, 11, 12, or 13 set~\citep{Wang2025Catalog2},  restrict the photometric redshift range to $0.1\leq z_{\rm ph}<0.5$,  and impose a photometric-redshift uncertainty cut of $\sigma_z<0.08$.

After applying these selection criteria, the four  photometric-redshift bins contain 1,838,387, 2,116,941, 1,134,574, and 434,827 galaxies, respectively, in order of increasing redshift. To characterize the angular selection function of the galaxy sample, we construct a random catalog by combining ten official DR8 random catalogs~\citep{LegacyDR8Randoms}. We restrict the random positions to the imaging bricks occupied by the parent North-field BGS sample and apply the same angular masks and exposure-count requirements as those imposed on the galaxies. The resulting catalog contains 232,103,583 random positions and is used to characterize the angular selection function for all four redshift bins.

\section{Theoretical angular power spectra}
\label{app:projection-kernels}

The angular auto- and cross-power spectra of galaxy number densities and FRB DMs encode complementary information on the underlying three-dimensional density perturbations. To establish the connection between these observables and cosmological structure growth,   we construct the corresponding projected fields on the celestial sphere. 
Let $\delta_g$, $\delta_e$, $\delta_m$, and $\delta_b$ denote the density contrasts of galaxy number, free electrons, total matter, and baryons, respectively. In terms of the matter and baryon perturbations, the projected fields can be written in the unified form
\begin{equation}
\begin{aligned}
X(\hat{\boldsymbol n})=\int dz \big\{&
W_X^m(z)\delta_m[\chi(z)\hat{\boldsymbol n},z] \\
&+W_X^b(z)\delta_b[\chi(z)\hat{\boldsymbol n},z]
\big\},
\end{aligned}
\label{eq-B1}
\end{equation}
where $X\in\{g,D\}$ denotes the projected galaxy overdensity or DM fluctuation field, $\chi(z)$ is the comoving radial distance, $\hat{\boldsymbol n}$ is the line-of-sight direction, and $W_X^u(z)$ is the radial projection kernel associated with component $u$.

For the galaxy field ($X=g$), adopting the linear bias relation $\delta_g=b_g\delta_m$ and weighting the galaxy overdensity by the normalized redshift distribution $n_g(z)$ of the galaxy sample~\citep{Crocce2011AngularClustering}, we obtain
\begin{equation}
W_g^m(z)=n_g(z)b_g,\qquad W_g^b(z)=0.
\label{eq:galaxy-projection-kernels}
\end{equation}
Here, $b_g$ is the galaxy bias parameter. To account for the radial smearing induced by photometric redshift uncertainties, we construct $n_g(z)$ for each photometric-redshift bin by stacking the individual Gaussian redshift probability distributions of the galaxies in that bin~\citep{Zhou2021LegacyPhotoz,Nicola2020HSCClustering},
\begin{equation}
n_g(z)=\frac{1}{\mathcal N_g}
\sum_{i=1}^{N_g}
\frac{\exp[-(z-\hat z_i)^2/(2\sigma_{z,i}^2)]}
{\sqrt{2\pi}\sigma_{z,i}},
\label{eq:galaxy-redshift-distribution}
\end{equation}
where $N_g$ is the total number of galaxies in the corresponding redshift bin, $\hat z_i$ and $\sigma_{z,i}$ denote the catalog photometric redshift and its associated uncertainty for the $i$th galaxy, respectively, and $\mathcal N_g$ ensures $\int dz\,n_g(z)=1$.

For the projected DM field ($X=D$), fluctuations arise from two distinct contributions: fluctuations in the intervening free-electron density,  which we approximate using  $\delta_e\simeq\delta_b$, and fluctuations in the spatial distribution of FRB sources, modeled as $\delta_f=b_f\delta_m$~\citep{Alonso2021DMAnisotropies}, where $b_f$ denotes the FRB source bias~\citep{MasuiSigurdson2015,Shirasaki2017FRBClustering,RafieiRavandi2020,RafieiRavandi2021}. Since free-electron density fluctuations at a given redshift contribute only to the DMs of FRBs located at  higher redshifts, the baryonic projection kernel in Eq.~\eqref{eq-B1} takes the form~\citep{Alonso2021DMAnisotropies,Wang2025Catalog2}
\begin{equation}
\begin{aligned}
W_D^b(z)&=\bar n_{e,0}(1+z)F_f(z)\frac{a(z)c}{\mathcal H(z)},\\
F_f(z)&=\int_z^\infty dz_f\,p_f(z_f),
\end{aligned}
\label{eq:frb-baryon-kernel}
\end{equation}
where $\bar n_{e,0}=1.86\times10^{-7}\ \mathrm{cm^{-3}}$ is the adopted mean comoving free-electron density, and $F_f(z)$ is the fraction of detected FRBs at redshifts greater than $z$. To account for the redshift-dependent detectability of FRBs, we model their normalized redshift distribution as~\citep{Wang2025Catalog2}
\begin{equation}
p_f(z)=\frac{1}{\mathcal N_f}\chi^2(z)\frac{a(z)c}{\mathcal H(z)}
\int_{x_{\min}(z)}^\infty dx\,x^{\alpha_{\rm FRB}}e^{-x},
\label{eq:frb-redshift-distribution}
\end{equation}
where $\chi^2(z)a(z)c/\mathcal H(z)$  is the comoving volume element per unit redshift and solid angle, and the integral describes the fraction of the Schechter-distributed source population above the detection threshold, with $x_{\min}(z)=d_L^2(z)/d_L^2(z_\star)$. Here, $\alpha_{\rm FRB}$ is the Schechter slope, $d_L(z)$ is the luminosity distance, $z_\star$ characterizes the detection horizon, and $\mathcal N_f$ ensures $\int dz\,p_f(z)=1$.

In addition to fluctuations in the intervening free-electron density, the clustering of FRB sources modulates the contributions of sources at different redshifts to the projected DM field. Since the mean DM depends on source redshift, this modulation gives rise to an additional contribution to the DM fluctuations.
The corresponding total matter projection kernel is given by~\citep{Alonso2021DMAnisotropies,Wang2025Catalog2}
\begin{equation}
\begin{aligned}
W_D^m(z)=b_fp_f(z)\biggl[&\mathrm{DM}_{\rm MW}
+\overline{\mathrm{DM}}_{\rm IGM}(z)\\
&+\frac{\mathrm{DM}_{H}}{1+z}
-\overline{\mathrm{DM}}_{\rm cat}\biggr],
\end{aligned}
\label{eq:frb-source-kernel}
\end{equation}
where $\mathrm{DM}_{\rm MW}$ is the mean residual Milky Way halo contribution, $\overline{\mathrm{DM}}_{\rm IGM}(z)$ is the mean intergalactic DM to redshift $z$~\citep{DengZhang2014CosmicDM,Macquart2020}, $\mathrm{DM}_{H}$ is the rest-frame host-galaxy DM contribution, and $\overline{\mathrm{DM}}_{\rm cat}=623.64\ \mathrm{pc\,cm^{-3}}$ denotes the mean Galactic-disk-subtracted DM of the observed FRB sample.

With these kernels, the angular power spectra before localization smoothing can be given in the Limber approximation~\citep{Limber1953,Kaiser1992Projection,Simon2007Limber,LoVerde2008}
\begin{equation}
 \begin{aligned}
  C_\ell^{XY}&\simeq \int dz\,\frac{\mathcal H(z)}{a(z)c\,\chi^2(z)}\\
  &\,\times\sum_{u,v\in\{m,b\}}W_X^u(z)W_Y^v(z)
   P_{uv}\!\left(\frac{\ell+1/2}{\chi(z)},z\right),
 \end{aligned}
 \label{eq:angular-power-definition}
\end{equation}
where $X,Y\in\{g,D\}$, $P_{uv}(k,z)$ denotes the three-dimensional auto- or cross-power spectrum of the total-matter ($m$) and baryon ($b$) density contrasts, and $c$ is the speed of light.
The three angular power spectra thus probe different combinations of the underlying baryon and total matter power spectra. While the galaxy auto-power spectrum depends only on $P_{mm}$, the galaxy--DM cross-power spectrum is additionally sensitive to $P_{mb}$,  and the DM auto-power spectrum also probes  $P_{bb}$. Moreover, the DM auto-power spectrum is independent of galaxy bias. Their joint analysis therefore provides complementary information on the growth of cosmic structure and the relation between baryonic and total matter fluctuations,  making it particularly promising for probing the differential growth induced by dark-sector interactions.

We model the angular smoothing due to finite FRB localization precision as $D_{\ell m}^{\rm obs}=B_\ell D_{\ell m}$, with the Gaussian window~\citep{Wang2025Catalog2,Zhai2026FRBtSZ}
\begin{equation}
B_\ell=\exp \left[-\frac{\ell^2}{2\ell_{\rm loc}^2}\right],
\label{eq:localization-smoothing}
\end{equation}
where $D_{\ell m}$ and $D_{\ell m}^{\rm obs}$ are the spherical-harmonic coefficients of the projected DM fluctuation field before and after smoothing, respectively, and $\ell_{\rm loc}$ sets the characteristic multipole scale of the localization-induced suppression. Consequently, the galaxy--DM cross-power spectrum and the DM auto-power spectrum acquire multiplicative factors of $B_\ell$ and $B_\ell^2$, respectively, while the galaxy auto-power spectrum remains unaffected by FRB localization uncertainties.

For simplicity, we adopt a common set of FRB population and observational parameters for all three cosmological models. These include the parameters entering the DM projection kernels ($\mathrm{DM}_{\rm MW}$, $\mathrm{DM}_{H}$, $b_f$, $\alpha_{\rm FRB}$, and $z_\star$), as well as the characteristic multipole scale $\ell_{\rm loc}$ describing localization-induced smoothing. Although these parameters remain weakly constrained by current observations, our sensitivity tests indicate that their variation has a limited impact on the relative differences between the DM-related angular power spectra predicted by the cosmological models considered. We therefore adopt the representative values obtained in Ref.~\cite{Wang2025Catalog2},

\begin{align}
 \mathrm{DM}_{\rm MW}&=80\ \mathrm{pc\,cm^{-3}}, &
 \mathrm{DM}_{H}&=191.8\ \mathrm{pc\,cm^{-3}},\nonumber\\
 b_f&=2.4, & \alpha_{\rm FRB}&=0.1,\nonumber\\
 z_\star&=1.2, & \ell_{\rm loc}&=3533.1.
 \label{eq:frb-fixed-population}
\end{align}
We note, however, that uncertainties in the FRB population and the distribution of free electrons may become increasingly important as the statistical precision of FRB measurements improves.  Our forecasts should therefore be interpreted as conditional on the adopted FRB population model and the modeling of the free-electron distribution.

\section{Parameter priors and posteriors}
\label{app:priors-posteriors} 

Table~\ref{tab:evidence-priors} summarizes the uniform priors adopted for the cosmological and galaxy-bias parameters  in our Bayesian evidence analysis.

\begin{table}[!htb]
 \centering
 \begin{minipage}{\columnwidth}
 \caption{Uniform priors adopted in the Bayesian evidence analysis, with $H_0$ in units of $\mathrm{km\,s^{-1}\,Mpc^{-1}}$. The four galaxy-bias parameters are included in analyses involving galaxy clustering.}
 \label{tab:evidence-priors}
 \begin{ruledtabular}
 \begin{tabular}{lc}
 Parameter & Uniform prior \\
 \hline
 $\ln(10^{10}A_s)$ & $[3.0,3.1]$ \\
 $n_s$ & $[0.9,1.1]$ \\
 $H_0$ & $[60,80]$ \\
 $\Omega_bh^2$ & $[0.020,0.025]$ \\
 $\Omega_ch^2$ & $[0.10,0.15]$ \\
 $\tau$ & $[0.03,0.10]$ \\
 \hline
 $b_{g,1}$ & $[0.90,1.30]$ \\
 $b_{g,2}$ & $[1.05,1.45]$ \\
 $b_{g,3}$ & $[1.30,1.75]$ \\
 $b_{g,4}$ & $[1.55,2.05]$ \\
 \hline
 $w_0w_a$CDM: $w_0$ & $[-3,1]$ \\
 $w_0w_a$CDM: $w_a$ & $[-3,2]$ \\
 CQ: $\lambda$ & $[0,2]$ \\
 CQ: $\beta$ & $[-0.1,0]$ \\
 \end{tabular}
 \end{ruledtabular}
 \end{minipage}
\end{table}

\begin{figure*}[!tp]
 \centering
 \includegraphics[height=0.35\textwidth]{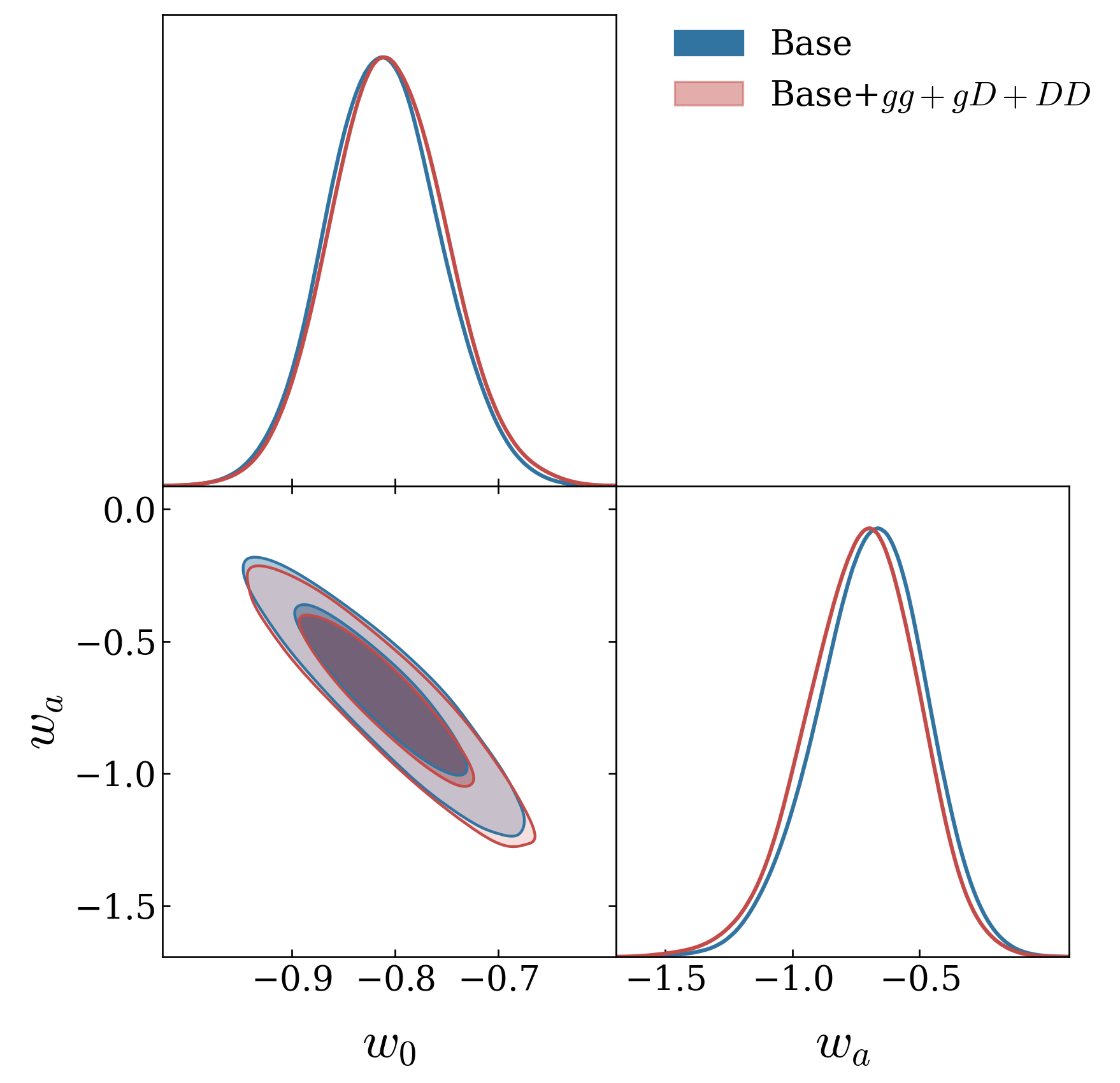}%
 \includegraphics[height=0.35\textwidth]{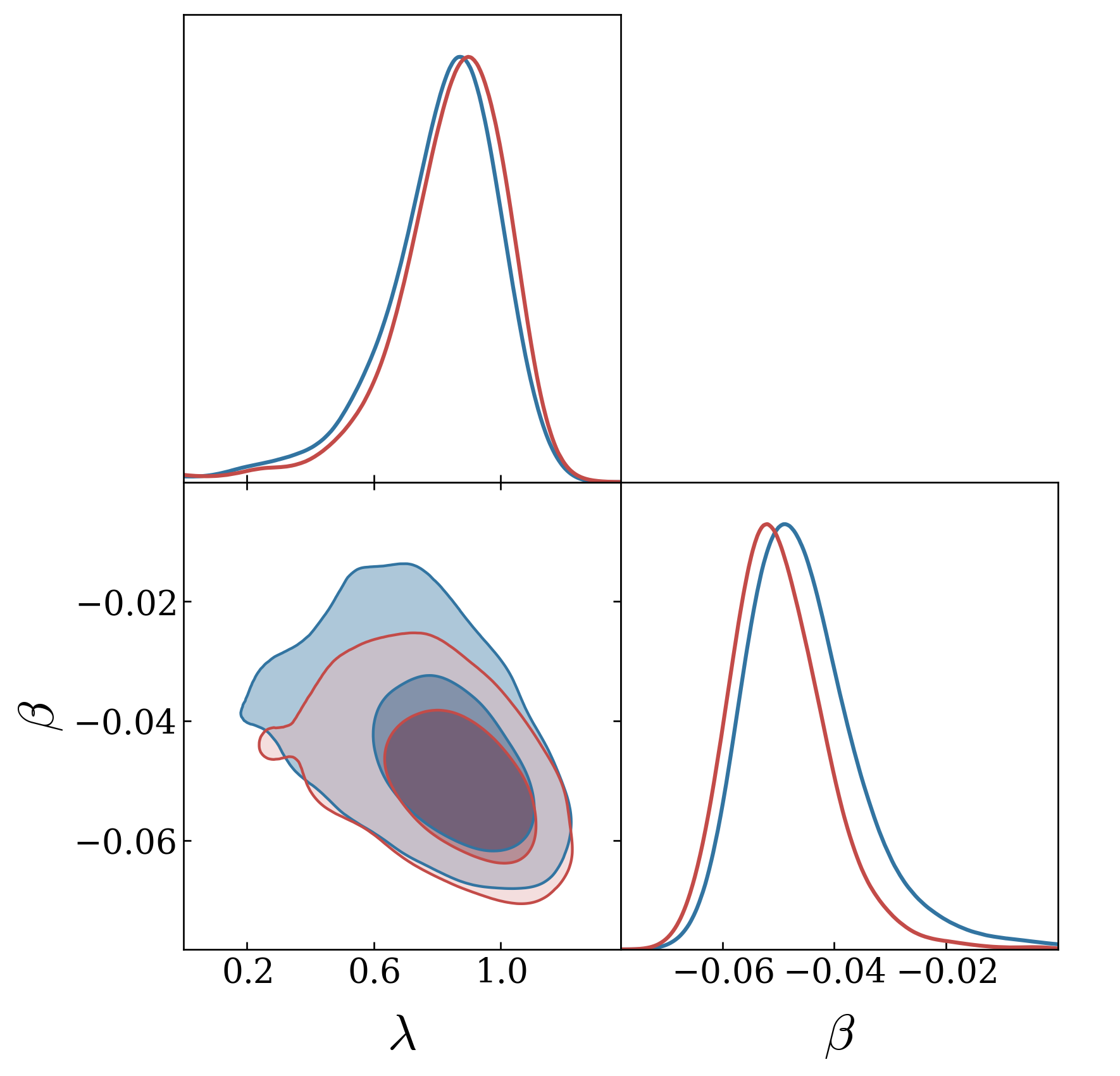}
 \caption{Marginalized posterior distributions of the dark energy parameters  from Base alone (blue) and Base+$gg$+$gD$+$DD$ (red): $(w_0,w_a)$ for $w_0w_a$CDM (left) and $(\lambda,\beta)$ for CQ (right).}
 \label{fig4}
\end{figure*}

Figure~\ref{fig4} compares the marginalized constraints  on the dark-energy parameters obtained from Base alone and from Base+$gg$+$gD$+$DD$. While the inclusion of the  angular spectra has little impact on constraints on $w_0$ and $w_a$ in $w_0w_a$CDM, it tightens the constraint on the coupling parameter $\beta$ in CQ, with relatively little improvement in the constraint on the potential slope $\lambda$. The enhanced  sensitivity to $\beta$ is consistent with the direct dependence of CDM perturbation evolution on the dark-sector coupling, as described by Eq.~\eqref{eq:cq-perturbations}.

\begin{figure}[!htb]
 \centering
 \includegraphics[width=0.8\columnwidth]{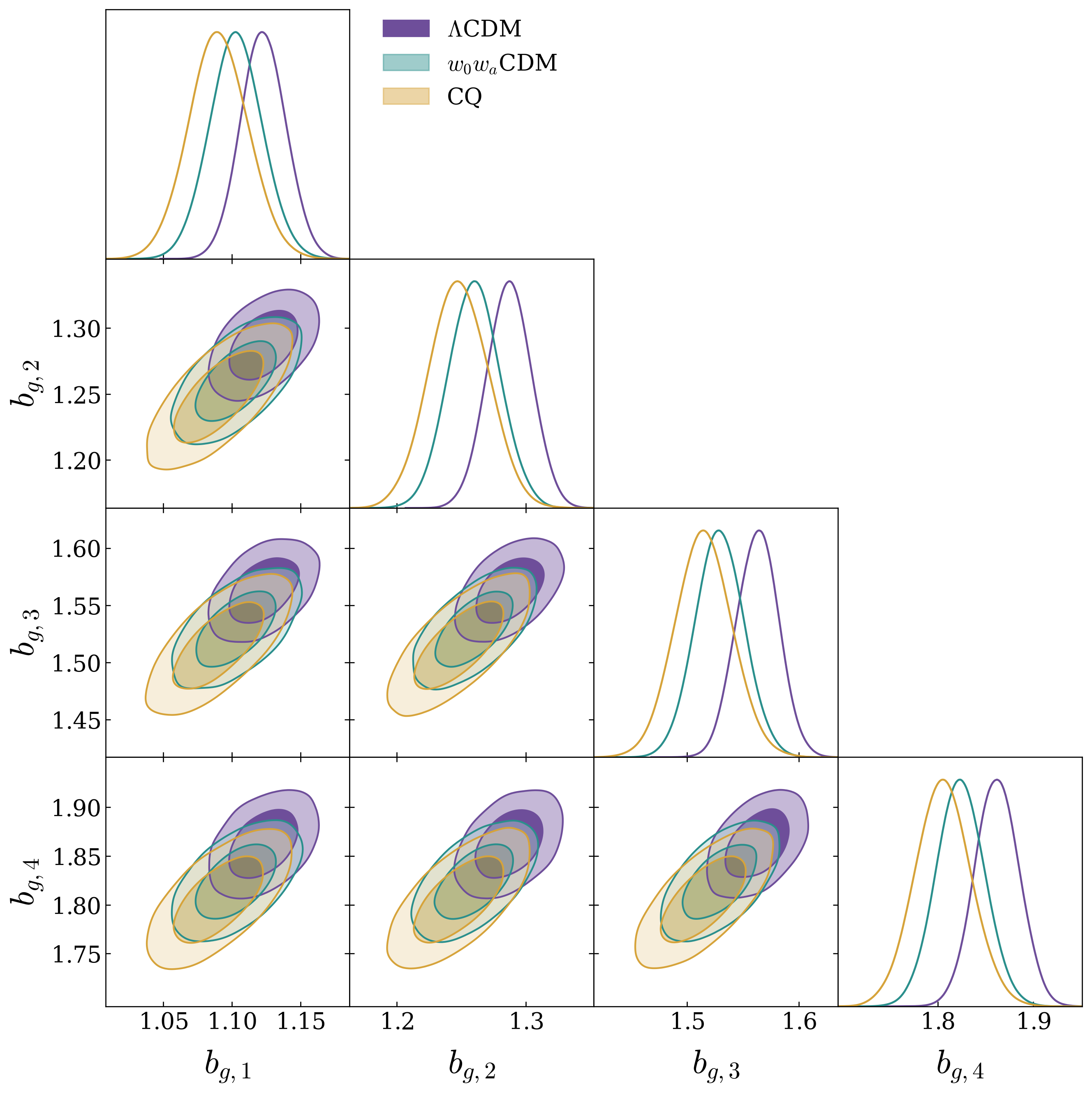}
 \caption{Marginalized posterior distributions of the galaxy-bias parameters in the four photometric-redshift bins for \lcdm{}, $w_0w_a$CDM, and CQ, obtained from Base+$gg$+$gD$+$DD$.}
 \label{fig5}
\end{figure}

Figure~\ref{fig5} presents the marginalized posteriors of the four galaxy-bias parameters obtained from Base+$gg$+$gD$+$DD$ for the three cosmological models. These  parameters relate galaxy number density fluctuations to the underlying  total matter  density fluctuations~\citep{FryGaztanaga1993Bias,DekelLahav1999Bias,Desjacques2018GalaxyBias}. Since $C_\ell^{gg}\propto b_{g,i}^2$ and $C_\ell^{gD}\propto b_{g,i}$ within each redshift bin,  variations in galaxy bias can partially compensate for cosmology-dependent differences in the clustering amplitudes, thereby reducing the ability of the angular spectra to discriminate between dark energy models.  Improved physical modeling of galaxy bias  or independent observational constraints on the bias parameters  could help alleviate this degeneracy and further enhance the discriminatory power of joint galaxy--FRB measurements. 
 
\section{Mock FRB catalogs}
\label{app:mock-frb}

 \noindent\begin{minipage}{\columnwidth}
 \makeatletter\def\@captype{table}\makeatother
 \centering
 \caption{Fiducial cosmological parameters for the mock FRB catalogs. $H_0$ is in $\mathrm{km\,s^{-1}\,Mpc^{-1}}$.}
 \label{tabIV}
 \begin{tabular*}{\columnwidth}{@{\extracolsep{\fill}}lclc@{}}
 \hline\hline
 Parameter & Value & Parameter & Value \\
 \hline
 $\ln(10^{10}A_s)$ & 3.0411 & $n_s$ & 0.9642 \\
 $H_0$ & 67.48 & $\tau$ & 0.05376 \\
 $\Omega_bh^2$ & 0.02214 & $\Omega_ch^2$ & 0.11831 \\
 $\lambda$ & 0.9547 & $\beta$ & $-0.05320$ \\
 \hline\hline
 \end{tabular*}
\end{minipage}\par\medskip

We generate mock FRB catalogs assuming the fiducial CQ cosmology specified in Table~\ref{tabIV}. Using \software{healpy}~\citep{Zonca2019Healpy}, we first generate  correlated Gaussian  realizations of galaxy and DM fields from their fiducial auto- and cross-spectra. We then condition the simulated DM field on the observed galaxy maps by propagating the differences between the observed and simulated galaxy fields 
through the fiducial galaxy--DM covariance. This procedure incorporates the observed galaxy distribution while preserving the statistical relation between the galaxy and DM fields specified by the fiducial cosmology.
This conditioning is restricted to multipoles $\ell\leq400$, while the higher multipoles of the DM field, extending to $\ell=1000$, retain their values from the initial Gaussian realization.

Mock FRB positions are sampled uniformly within the common galaxy--FRB survey footprint, and the conditioned DM fluctuation field is evaluated at these positions. To account for stochastic source-to-source DM variations, we independently sample from the centered empirical CHIME DM distribution~\citep{Efron1979Bootstrap}, rescaled to an assumed observer-frame rms of $100\ \mathrm{pc\,cm^{-3}}$. We generate  a catalog containing $2\times 10^6$ FRBs and select a subset of $2\times 10^5$ sources from the same catalog, ensuring  that the two mock samples share a common underlying sky realization. This construction allows us to isolate the impact of increasing the FRB sample size while minimizing differences arising from independent realizations of the underlying density fields.
The resulting forecasts are therefore conditional on the adopted fiducial cosmology, FRB population model, DM scatter, and underlying sky realization.

\end{document}